# Securing Public Infrastructure Data in Commercial Cloud Environments: The Promise of Homomorphic Encryption

Abdullah Al Mamun[1] and Mashrur Chowdhury[2]

[1]Ph.D. Student, Glenn Department of Civil Engineering, Clemson University, Clemson, SC 29634; email: abdullm@clemson.edu (Corresponding author)

[2]Eugene Douglas Mays Chair of Transportation, Glenn Department of Civil Engineering, Clemson University, Clemson, SC 29634; email: mac@clemson.edu

## Introduction

Public infrastructure agencies, including public works departments, transportation departments, and utility management organizations, increasingly rely on data-driven approaches to monitor, manage, and operate civil infrastructure systems. Water utility services collect consumption data from smart meters, transportation agencies collect data from connected vehicles and roadside units, contractors monitor workers on construction sites, bridge operators monitor structural health, and dam and landfill operators collect measurements from instruments deployed in remote or hazardous locations. Managing and analyzing these infrastructure data present challenges associated with the five Vs of big data: managing increasing quantities (volume), generation rates (velocity), and diversity (variety) of data while ensuring their reliability (veracity) and extracting useful insights for decision-making (value). These challenges, in addition to increasingly complex analytical tasks, place substantial demands on the computing and storage resources of public infrastructure agencies. Commercial cloud platforms offer several advantages, including on-demand access to computing and storage resources, dynamic scalability, and usage-based pricing that reduces the need to establish and maintain dedicated computing infrastructure (Deng et al. 2021; Salek et al. 2022).

Despite these advantages, public infrastructure agencies may be reluctant to transfer sensitive data outside their trusted information technology (IT) environments because of privacy and confidentiality concerns (Sarkar et al. 2024). These concerns are reinforced by recent reports identifying gaps in cloud security practices at public agencies (City of Minneapolis 2025; GAO 2026). Although commercial cloud platforms offer encryption to protect data in storage and in transit, conventional cloud-based computation typically requires data to be decrypted before analysis, potentially exposing sensitive information to the cloud provider or an adversary who gains unauthorized cloud access. Infrastructure data can be sensitive for personal privacy and infrastructure security reasons. For example, smart water meter readings can reveal households’ daily activities (Cardell-Oliver et al. 2024), while certain dam and levee inundation maps may contain security-sensitive information that warrants restricted disclosure (USACE 2024). The ASCE Code of Ethics also requires engineers to maintain the confidentiality of their clients’ and employers’ identified proprietary information (ASCE 2020). These concerns raise a critical question: How can public infrastructure agencies leverage commercial cloud computing resources while preserving the privacy and confidentiality of the data they seek to analyze?

In this Forum, we make three arguments. First, among existing privacy-preserving approaches, homomorphic encryption (HE) offers a particularly promising solution for public infrastructure agencies because it enables commercial cloud providers to perform computations directly on encrypted data without accessing the underlying plaintext information or deliberately compromising analytical accuracy for privacy protection. Second, although HE provides strong privacy-preserving capabilities, the expansion of encrypted data can impose substantial communication overhead. Hybrid homomorphic encryption (HHE) can significantly reduce this burden by maintaining compact ciphertexts during data transmission while shifting additional computational operations to the cloud. Third, the choice between HE and HHE for public infrastructure agencies depends on application-specific computational requirements, field communication network capacity, and cloud computing costs. Direct HE may be practical for agencies with access to high-bandwidth communication networks, whereas HHE may be more suitable for agencies relying on battery-powered field devices or operating over bandwidth-constrained networks, provided that the additional cloud-side computational costs and processing latency are acceptable. To illustrate these arguments, we consider a public water utility that operates 10,000 battery-powered smart water meters and uses commercial cloud computing to estimate hourly neighborhood-level water demand for water distribution system planning and management, without exposing individual household water consumption data.

## Protecting Data Privacy during Cloud-Based Computation

Public infrastructure agencies can employ various privacy-preserving approaches when using commercial cloud platforms. Pseudonymization replaces personal identifiers, such as household addresses or account numbers, with randomly assigned codes. However, individual water consumption readings remain accessible to the cloud, and distinctive consumption patterns may enable household re-identification (Cardell-Oliver et al. 2024). Differential privacy (DP) introduces calibrated random noise to limit what can be inferred about individual households. Central DP requires a trusted computing party. Therefore, the utility service must either calculate neighborhood water demand and add noise locally or trust the cloud with the original readings. In contrast, local DP adds noise to each meter reading before transmission to the cloud. However, the accumulated noise in local DP generally reduces aggregate accuracy compared with central DP for comparable privacy protection (Near et al. 2025). Secure multiparty computation (MPC) enables multiple computing parties to analyze data jointly without revealing their private inputs to one another. Common distributed MPC implementations, however, require coordination and communication among independently operated computing parties, increasing deployment complexity and sensitivity to network latency (Taubert et al. 2026). For the water utility example provided in this Forum, HE enables a single commercial cloud to calculate neighborhood water demand directly from encrypted household readings. Unlike pseudonymization and cloud-based central DP, HE does not expose the original readings to the cloud. Furthermore, HE does not require adding privacy-preserving noise to the data or aggregated results, as in DP, or coordinating multiple computing parties, as in common distributed MPC implementations (Fig. 1).

Fig. 1 illustrates the three fundamental steps of HE: encryption, computation on encrypted data, and decryption. The water utility service generates two cryptographic keys: a public key distributed to all smart meters and a secret key retained exclusively by the utility service. Each meter encrypts its readings using the public key before transmitting them to the commercial cloud. HE allows the cloud to aggregate encrypted household readings by neighborhood without decrypting them. The cloud returns encrypted totals, which the utility service decrypts using its secret key to obtain neighborhood water demand. Consequently, neither individual household readings nor calculated neighborhood water demand is exposed to the cloud in plaintext.

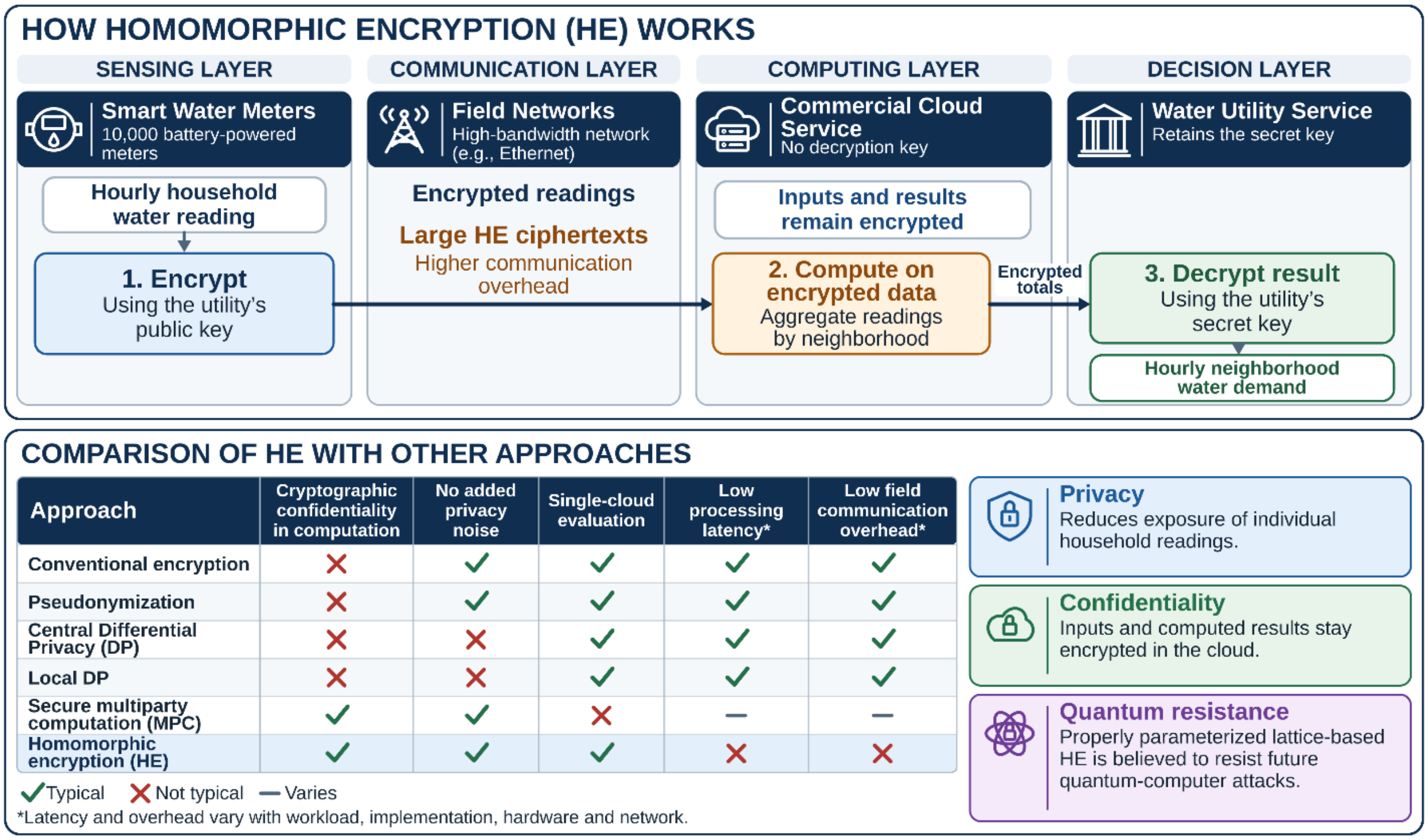

| Approach | Cryptographic confidentiality in computation | No added privacy noise | Single-cloud evaluation | Low processing latency* | Low field communication overhead* |
| --- | --- | --- | --- | --- | --- |
| Conventional encryption | ✗ | ✓ | ✓ | ✓ | ✓ |
| Pseudonymization | ✗ | ✓ | ✓ | ✓ | ✓ |
| Central Differential Privacy (DP) | ✗ | ✗ | ✓ | ✓ | ✓ |
| Local DP | ✗ | ✗ | ✓ | ✓ | ✓ |
| Secure multiparty computation (MPC) | ✓ | ✓ | ✗ | – | – |
| Homomorphic encryption (HE) | ✓ | ✓ | ✓ | ✗ | ✗ |

✓ Typical ✗ Not typical – Varies

*Latency and overhead vary with workload, implementation, hardware and network.

Fig. 1. Homomorphic encryption (HE) workflow for cloud-based water demand estimation and comparison with other privacy-preserving approaches.

Modern HE schemes support various computational operations required in civil engineering applications. The Brakerski-Fan-Vercauteren (BFV) and Brakerski-Gentry-Vaikuntanathan (BGV) schemes support exact modular integer arithmetic, whereas the Cheon-Kim-Kim-Song (CKKS) scheme supports approximate arithmetic on real-valued data. Fully homomorphic encryption over the torus (TFHE) is particularly suitable for logical and comparison operations, including threshold-based decision-making. These modern lattice-based HE schemes, when appropriately parameterized, are believed to resist attacks from future quantum computers (Bossuat et al. 2025). This capability is particularly important for public infrastructure agencies that manage systems with long operational lifetimes and data with long-term confidentiality requirements. The growing urgency of quantum-resistant data protection is further underscored by a December 2026 advisory from the National Security Agency (NSA) calling for an accelerated transition to post-quantum cryptography in national security systems (NSA 2026). Despite these advantages, HE generally introduces greater computational and communication overhead than pseudonymization and DP. The following section discusses the communication burden of HE in resource-constrained field networks and how HHE can ease this burden.

## Addressing the Communication Burden of HE through HHE

HE ciphertexts are substantially larger than the original data, with their sizes depending on the cryptographic parameters and computational requirements. For example, a BFV configuration providing 128-bit classical security and supporting ten successive multiplication levels yields an estimated ciphertext size of 1.47 MB (Bossuat et al. 2025), even when encrypting a single 4-byte water consumption measurement. The number of multiplication levels refers to how many sequential multiplications can be performed on encrypted data, with more levels generally requiring larger cryptographic parameters and ciphertexts. Such ciphertext expansion is particularly challenging for field networks designed to transmit small amounts of sensor data. Consider LoRaWAN, a low-power wide-area communication protocol designed for long-range communication with battery-powered devices. In the United States, the maximum application payload of a LoRaWAN uplink ranges from 11 to 242 bytes, depending on the data rate (LoRa Alliance 2025). While an unencrypted meter reading can typically fit within a single LoRaWAN uplink, transmitting a 1.47 MB ciphertext would require more than 6,000 LoRaWAN uplinks, even at the largest supported payload. For the water utility example in this Forum, assuming each of the 10,000 meters transmits one such ciphertext hourly, more than 60 million uplinks would be required per hour, compared with 10,000 uplinks for unencrypted readings. Such communication overhead can substantially increase transmission latency, network utilization, and battery energy consumption. Upgrading the physical infrastructure that supports cloud-based applications, such as communication networks connecting field devices to the cloud, can be difficult and costly. In addition, battery-powered field devices face additional constraints in energy availability, computing capacity, and communication capabilities.

HHE addresses this challenge by combining symmetric encryption with HE (Fig. 2). Each smart meter encrypts its readings using a symmetric cipher that produces substantially smaller ciphertexts. During initial setup or key refresh, the utility service encrypts each meter’s symmetric key using its HE public key and sends the encrypted key to the commercial cloud through its own secure network. Using these encrypted keys, the cloud performs the symmetric decryption operations homomorphically, converting compact symmetric ciphertexts into HE ciphertexts without accessing the original readings or symmetric keys. This process, known as transciphering, enables subsequent homomorphic computation in the same manner as direct HE (Dobraunig et al. 2023).

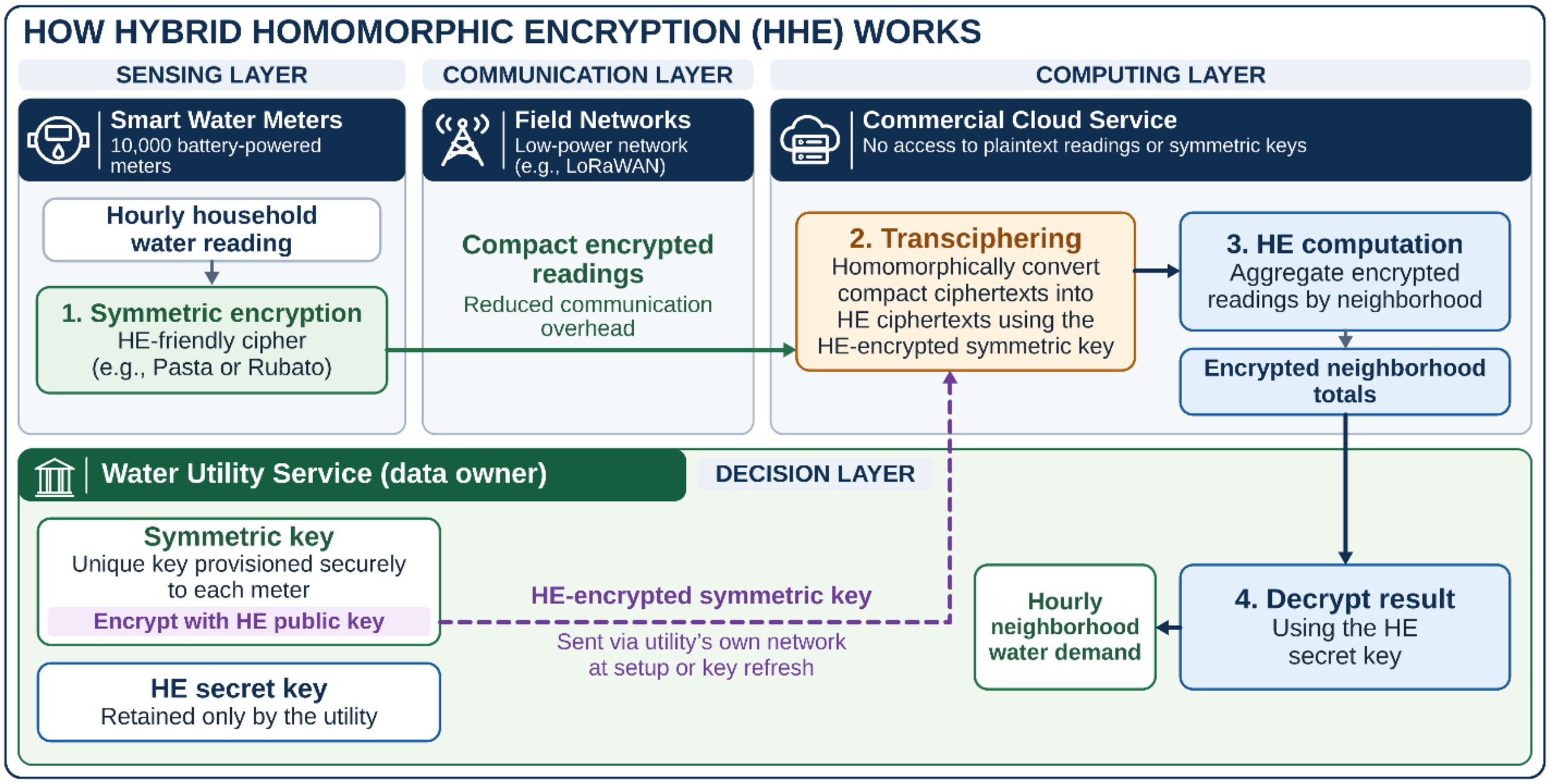

Fig. 2. Hybrid homomorphic encryption (HHE) workflow for cloud-based water demand estimation over bandwidth-constrained field networks.

The choice of symmetric cipher in HHE is particularly important because the computational cost of transciphering depends on how efficiently its decryption operations can be performed homomorphically. Although conventional symmetric ciphers, such as the Advanced Encryption Standard (AES), are efficient for ordinary encryption and decryption, performing their decryption operations with HE-encrypted symmetric keys during transciphering can be computationally expensive. To address this limitation, specialized symmetric ciphers, such as Pasta and Rubato, have been developed for HHE. Pasta is designed for exact modular arithmetic with BFV or BGV (Dobraunig et al. 2023), whereas Rubato is designed for approximate arithmetic with CKKS (Ha et al. 2022). Published evaluations of these ciphers demonstrate the potential communication benefits of HHE. For example, under evaluated configurations, Rubato produces ciphertexts only 1.26-1.31 times the original data size (Ha et al. 2022). In another benchmark involving 1,000 transmissions of 200 data values each, Pasta-3-based HHE reduced client-to-server communication by 99.98% (from approximately 7.4 GB to 1.5 MB) after initial key setup, at the expense of a 10.8-fold increase in server-side computation time compared with direct HE (Dobraunig et al. 2023). HHE can also retain quantum resistance when its symmetric encryption and HE components are appropriately selected and parameterized. These findings highlight the potential of HHE to alleviate communication constraints in field networks by leveraging scalable cloud computing resources. However, the additional cloud-side computation required for transciphering and the associated costs must be considered when selecting between HE and HHE, as discussed in the following section.

## Selecting between HE and HHE for Public Infrastructure Agencies

Before selecting between HE and HHE, public infrastructure agencies should consider whether computation on encrypted data can meet their application requirements, such as analytical accuracy and end-to-end latency. Both approaches are promising for privacy-preserving cloud computations involving infrastructure demand estimation (e.g., water demand and public transit ridership), traffic statistics (e.g., average vehicle speed and traffic volume), regression-based forecasting (e.g., air-quality and traffic flow), and long-term structural health monitoring (e.g., trends in bridge strain and dam deformation). Machine learning inference on encrypted data is also feasible, although its computational efficiency depends on model complexity and the HE implementation (Taubert et al. 2026). However, computational and communication overhead may limit the applicability of both approaches to time-critical applications. Applications requiring stringent response times, such as connected vehicle collision warning (Deng et al.

2021) and active seismic control of structures (Tsuji and Nakamura 2016), may currently be better supported by local computation within trusted field devices or agency-controlled computing systems.

For suitable applications, field communication network capacity plays an important role in selecting between HE and HHE. Direct HE may be practical for agencies with high-bandwidth networks or field devices capable of packing multiple measurements into a single ciphertext. For example, a roadside unit connected to the cloud through a high-bandwidth wired network may accommodate HE ciphertexts without significant communication constraints. Conversely, HHE may be preferable for battery-powered smart meters, construction worker location tags, or remote dam and levee monitoring instruments that frequently transmit small amounts of data over bandwidth-constrained networks. However, agencies should evaluate whether savings in communication, battery energy consumption, and network infrastructure upgrades justify the additional cloud computing costs of transciphering.

HE and HHE protect data confidentiality during computation but do not inherently prevent inferences of sensitive information from disclosed decrypted results or guarantee computational correctness. The quantitative examples in this Forum are based on published cryptographic configurations and laboratory benchmarks rather than operational civil infrastructure deployments. Future research should evaluate end-to-end latency, communication reliability, battery energy consumption, cryptographic key management, and lifecycle costs through large-scale field trials to guide implementation by public infrastructure agencies.

## Conclusions

HE offers public infrastructure agencies a promising means of leveraging commercial cloud computing without exposing sensitive infrastructure data during computation. HHE extends this opportunity to agencies operating resource-constrained field devices and communication networks. Although further research is needed to establish their practical feasibility, these technologies provide an opportunity to rethink how sensitive data are managed and analyzed outside trusted agency IT environments. As public infrastructure agencies increasingly embrace cloud computing in an era of rapid advancements in big data, artificial intelligence, and quantum computing, the civil engineering community should move toward analytical systems in which data privacy and confidentiality are integral considerations throughout the data lifecycle, including during computation.

## Data Availability Statement

No data, models, or code were generated or used during the study.

## Acknowledgement

This research was supported by the National Center for Transportation Cybersecurity and Resiliency (TraCR), a U.S. Department of Transportation National University Transportation Center headquartered at Clemson University, Clemson, South Carolina. Any opinions, findings, conclusions, and recommendations expressed in this material are those of the authors and do not necessarily reflect the views of TraCR, and the U.S. Government assumes no liability for the contents or use thereof.